\documentclass[10pt,conference]{IEEEtran}
\IEEEoverridecommandlockouts
\usepackage{cite}
\usepackage{amsmath,amssymb,amsfonts}
\usepackage{algorithmic}
\usepackage{graphicx}
\usepackage{textcomp}
\usepackage{xcolor}
\def\BibTeX{{\rm B\kern-.05em{\sc i\kern-.025em b}\kern-.08em
    T\kern-.1667em\lower.7ex\hbox{E}\kern-.125emX}}

\usepackage{caption}
\usepackage{subcaption}
\usepackage[framemethod=tikz]{mdframed}
\usepackage{url}
\usepackage{booktabs}
\usepackage{makecell}
\usepackage{tabularx}
\newcolumntype{Y}{>{\centering\arraybackslash}X}
\usepackage{mathabx}
\renewcommand{\leq}{\varleq}

\usepackage{stfloats} 
\usepackage[normalem]{ulem}
\usepackage{multirow}

\begin{document}

\title{Deep Reinforcement Learning Based \\Coordinated TDMA for IEEE 802.11bn (Wi-Fi 8)\\

\vspace{-3pt}

\author{\IEEEauthorblockN{Seungmin Lee\IEEEauthorrefmark{1},
Changmin Lee\IEEEauthorrefmark{1},
Si-Chan Noh\IEEEauthorrefmark{2}, and
Joonsoo Lee\IEEEauthorrefmark{2}}
\thanks{Seungmin Lee\IEEEauthorrefmark{1} and Changmin Lee\IEEEauthorrefmark{1} are co-first authors. Changmin Lee was with Newratek, INC., Seoul, Korea. He is now with Yonsei University, Seoul, Korea. 
This work was supported by the Technology Innovation Program (Project No. RS-2026-25540690, Development of a Functional-Safety-Based Wireless BMS SoC for Real-Time Monitoring of Vehicle Battery Cells) funded by the Ministry of Trade, Industry and Resources (MOTIR, Korea).
}
\IEEEauthorblockA{\IEEEauthorrefmark{1}Newratek, Seoul, South Korea, 
}
\IEEEauthorblockA{\IEEEauthorrefmark{2}Newracom, Irvine, CA, USA}
\IEEEauthorblockA{Emails: 
\IEEEauthorrefmark{1}sm.lee@newratek.com;
\IEEEauthorrefmark{1}cm.lee@yonsei.ac.kr; 
\IEEEauthorrefmark{2}\{sc.noh, js.lee\}@newracom.com}
}
\vspace{-10pt}
}

\maketitle
\begin{abstract}
%
IEEE 802.11bn proposes multi‑access point coordination (MAPC) techniques to efficiently support next‑generation applications requiring ultra high‑reliability. Among these techniques, coordinated TDMA (Co‑TDMA) has attracted attention for its simplicity and its effectiveness in reducing worst‑case latency. However, the performance depends on how transmissions are scheduled within a transmission opportunity (TXOP). We propose an on-device online learning framework for Co-TDMA scheduling based on a memory- and compute-efficient DRL algorithm, combined with a reward design that regulates the latency-throughput trade-off. We demonstrate that the proposed approach reduces the worst-case latency of voice (VO) traffic in networks congested with video (VI) traffic, and analyze its impact on overlapping legacy networks.
\end{abstract}


\vspace{-9pt}
\section{Introduction}
\label{Intro}
\vspace{-4pt}

In IEEE 802.11 standard, supporting low-latency (LL) communication has become increasingly important due to the emergence of real-time applications (RTAs) such as real-time mobile-gaming (RTMG), augmented/virtual reality (AR/VR), and digital twins for manufacturing~\cite{Giordano2024}. In response to these demands, multi-access point coordination (MAPC) framework was introduced as a key technology in IEEE 802.11bn standard.
The MAPC framework comprises various coordinated schemes, including coordinated TDMA (Co-TDMA), coordinated spatial reuse (Co-SR), coordinated beamforming (Co-BF), coordinated restricted target wake time (Co-RTWT), and coordinated channel recommendation (Co-CR)~\cite{IEEE802.11bn, Noh2024}.

Co-TDMA can contribute to reducing the worst-case latency of RTAs by enabling transmission opportunity (TXOP) sharing among APs~\cite{Lee2025}. Many RTAs require stringent intra-BSS latency, considering worst-case latency requirements~\cite{RTA-TIG-report}. Given that the maximum TXOP duration is typically 2–4 ms, meeting such latency bounds for LL traffic during TXOP is challenging, particularly in congested networks targeted by Co-TDMA. Therefore, the sharing AP must judiciously decide when to serve intra-BSS LL traffic and when to initiate Co-TDMA within its TXOP.

Effective scheduling requires a mathematical model that captures collision probabilities and delay dynamics under AP transmissions. 
Prior studies have employed Markov chains to model state transition probabilities to capture the throughput and latency dynamics of AP and STA~\cite{Bellalta2025,Derakhshani2018}.
However, these models inevitably involve certain assumptions and approximations, such as interference approximation and simplified collision processes.
We adopt a model-free approach based on deep reinforcement learning (DRL) that interacts with the Wi-Fi environment to approximate the state transition probability model. We further propose an on-device online learning method that continuously adapts to the time-varying situation caused by STA mobility to reduce worst-case latency.

The application of AI/ML in Wi-Fi networks has been widely studied, and several works have explored leveraging on-device online learning for network optimization
~\cite{Szott2022, Chen2021, Wojnar2025, Du2025}. 
Online learning provides improved security by keeping the model on-device, adaptation to individual network characteristics, and rapid responsiveness to dynamic network conditions.

In~\cite{Chen2021}, the authors employed a double deep Q-network (DDQN), a representative DRL algorithm, to adaptively adjust the data transmission rate under dynamic network conditions. 
In~\cite{Wojnar2025}, a tabular-based RL approach was proposed to find optimal Co-SR pairs, thereby improving the effective data rate. In~\cite{Du2025}, a DQN was employed to optimize Co-SR operations, focusing on throughput, latency, and medium access control protocol data unit (MPDU) loss.
Co-TDMA is a key technology in the MAPC framework; however, to the best of our knowledge, AI/ML-based optimization for Co-TDMA has received little attention. This study proposes a DRL-based on-device online learning framework for Co-TDMA scheduling. Specifically, we introduce a memory-efficient learning scheme based on Monte Carlo (MC) estimation and a refined reward structure that enables the effective regulation of network latency through intuitive parameter tuning.

Key contributions of our study are as follows:
\begin{itemize}
    \vspace{-3pt}
    \item We propose an on-device online learning framework for Co-TDMA scheduling in IEEE 802.11bn to minimize worst-case latency for RTAs, by introducing a memory efficient learning scheme based on a MC approach.
    \item We design a refined reward structure that enables the effective regulation of network latency through straightforward parameter tuning.
    \item We demonstrate that the proposed scheduling method effectively reduces the worst-case latency of voice (VO) traffic (LL traffic) in networks heavily congested with video (VI) traffic, based on system-level simulations.
\end{itemize}

\section{System Model}
\label{framework}
\vspace{-3pt}

\begin{figure}[t]
    \centering
    \includegraphics[width=0.72\linewidth]{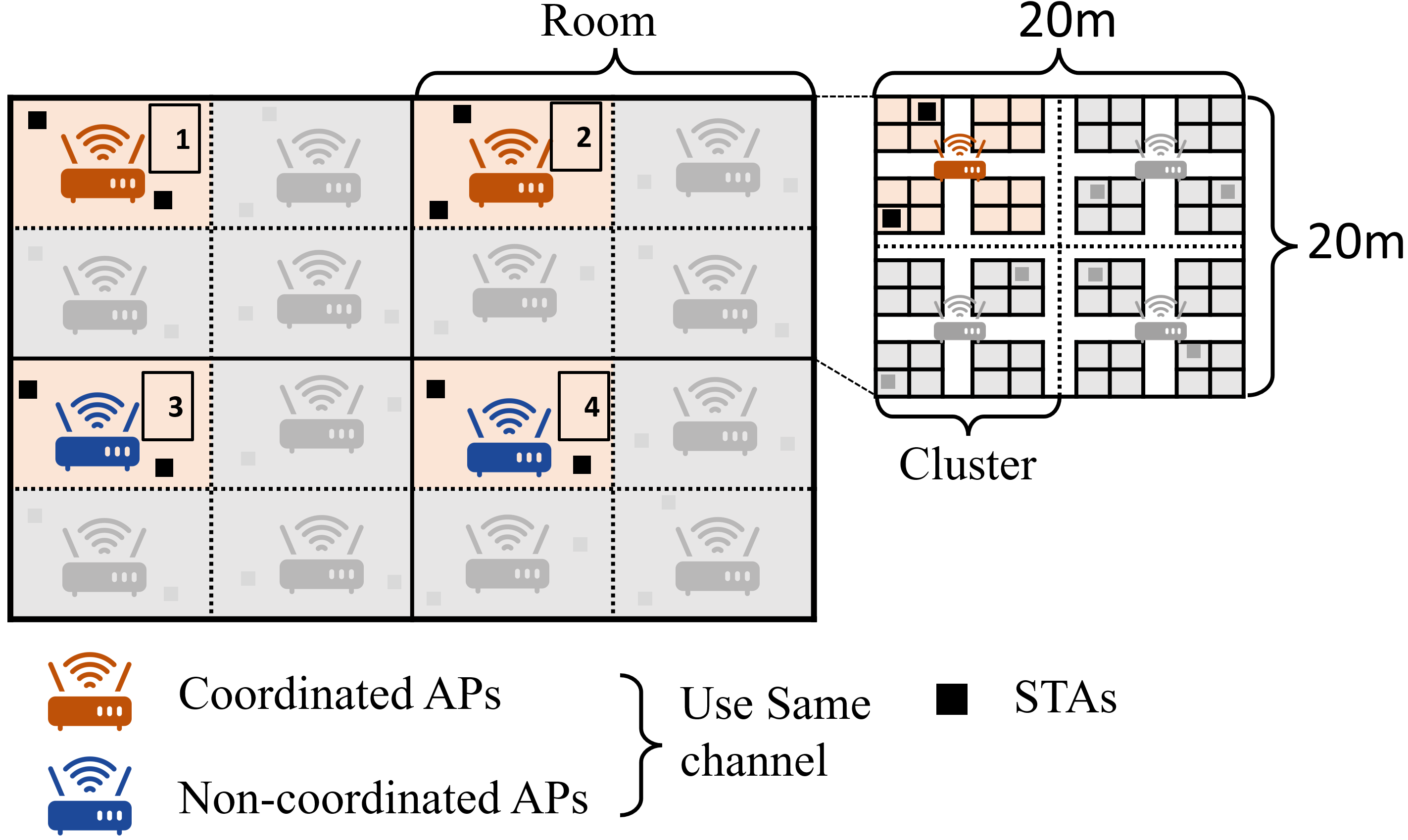}\vspace{-5pt}
    \caption{Enterprise topology with MAPC~\cite{Lee2025,Porat2016}}
    \label{fig:system_topology}
    \vspace{-19pt}
\end{figure}

We consider an enterprise Wi-Fi environment $\mathcal{B}_{tot}=\{\mathcal{B}_{co},\mathcal{B}_{un}\}$ comprising a coordinated BSS (Co-BSS) $\mathcal{B}_{co} = \{\mathcal{B}_{shr}, \mathcal{B}_{shd}\}$ and non-coordinated legacy BSSs (non-Co-BSS) $\mathcal{B}_{un} = \{\mathcal{B}_{un,1}, \mathcal{B}_{un,2}\}$~\cite{Porat2016}. These BSSs are arranged in a $2 \times 2$ grid with an inter-AP distance of 20m to induce significant overlapping BSS (OBSS) interference, as shown in Fig.~\ref{fig:system_topology}. 
While legacy APs ($AP_{un,k} \in \mathcal{B}_{un}$) support only conventional downlink (DL) or uplink (UL) transmissions, coordinated APs ($AP_{shr}, AP_{shd} \in \mathcal{B}_{co}$) are capable of Co-TDMA operations. This setup allows for an observation of how MAPC and DRL-driven BSSs impact the OBSSs. STAs are randomly deployed and redistributed every 5s to depict time-varying situation. 

Let $\mathcal{K}_{b}$ be the set of all traffic generated within each BSS $b \!\in\! \mathcal{B}_{tot}$. We specifically focus on VI traffic $i \in \mathcal{I}_{b}$ and VO traffic $j \in \mathcal{J}_{b}$, where $\mathcal{I}_{b}, \mathcal{J}_{b} \subset \mathcal{K}_{b}$. These are characterized by the \textit{buffered video (BV)} and \textit{RTMG} models, respectively \cite{Porat2016}.  
In particular, \textit{BV 6} category is used for VI traffic to impose stringent delay conditions on VO traffic processing.
Within a VI TXOP, the DL and Co-TDMA phases are dedicated to VI and VO, respectively, while the UL phase can support both classes. For VO TXOPs, only VO traffic is handled across all phases.
We evaluate the worst-case latency using the 95th percentile end-to-end (95P E2E) latency as the primary metric. 

We model the system in discrete-time at two levels: TXOPs ($\tau \in \{1,2,\dots\}$) for channel access events and steps ($t\in\{1,\cdots,T\}$) within each $\tau$ for sequential transmission. 
Upon acquiring a TXOP $\tau$, the $AP_{shr}$ (acting as the DRL agent) first exchanges an initial control frame (ICF) and response (ICR) with the $AP_{shd}$ to inquire if it requires shared TXOP at $\tau$. In this study, we assume that buffered data and network information for learning are shared during the ICF-ICR exchange. To preserve the legacy contention baseline, the first transmission ($t=1$) at $\tau$ is strictly allocated for the DL. For subsequent transmissions $t\ge2$, the $AP_{shr}$ adaptively selects an action $a_{t}^{\tau} \in \{\text{DL, UL, Co-TDMA}\}$. If $a_{t}^{\tau} = \text{Co-TDMA}$, the $AP_{shr}$ allocates a portion of the residual TXOP to the $AP_{shd}$. The $AP_{shd}$ transmits using a rule-based strategy~\cite{Lee2025}. Upon the completion, the TXOP returns to the $AP_{shr}$ for the next action $a_{t+1}^{\tau}$ if the channel is clear. This process repeats until the residual TXOP is depleted, ending with a termination control frame. This process is illustrated in Fig.~\ref{fig:ai-ml-framework}. Meanwhile, the legacy APs in $\mathcal{B}_{un}$ operate using a baseline round-robin DL/UL scheduling. Each TXOP begins with DL, followed by alternating UL and DL transmissions. 

\vspace{-4pt}
\subsection{Problem Formulation}
\vspace{-3pt}

We decouple the action $a_{t}^{\tau}$ of $AP_{shr}$ from MPDU-level Resource Unit (RU) allocation. As detailed RU scheduling is handled by the underlying MAC protocol and lies outside our scope, we abstract its outcome using a dependent indicator $x^{\tau}_{t, k}(a^{\tau}_{t}) \!\in\! \{0,\! 1\}$, which equals $1$ if traffic $k \!\in \!\mathcal{K}_{co}$ is scheduled under the selected behavior $a^{\tau}_{t}$, and $0$ otherwise.
Due to the stochastic nature of wireless channels, successful delivery of scheduled traffic cannot be guaranteed. Let $\psi^{\tau}_{t, k}\! \in\! \{0,\! 1\}$  be a random variable representing the latent channel state, which equals $1$ if a transmission attempt would be successful 
, and $0$ otherwise. Consequently, the actual successful delivery of traffic $k$ is denoted by the indicator $c^{\tau}_{t, k} \!=\! x^{\tau}_{t, k}(a^{\tau}_t) \!\cdot \!\psi^{\tau}_{t, k}$, satisfying the condition $\sum_{\tau}\! \sum_{t} c^{\tau}_{t, k}\!\le \!1$. Accordingly, under the constraint $x^{\tau}_{t, k} \le 1 - \sum_{(\tau', t') < (\tau, t)} c^{\tau'}_{t', k}$, where $(\tau', t') \!<\! (\tau, t)$ denotes temporal precedence, the scheduling variable $x^{\tau}_{t, k}$ is permanently set to 0 once $c^{\tau'}_{t', k}$ becomes 1.

The E2E latency of a successfully delivered traffic $k$, denoted by $d_k$, consists of the accumulated waiting time across multiple TXOPs and the service time within the successful TXOP. Specifically, $d_k$ is expressed as:\vspace{-7pt}

\begin{equation}
    d_k = \sum_{\tau} \sum_{t} c^{\tau}_{t,k}\cdot\left( W^{\tau}_{k} + S^{\tau}_{t, k} \right).
\end{equation}\vspace{-14pt}

Here, $S^{\tau}_{t, k}$ denotes the service time from the beginning of TXOP $\tau$ until the successful delivery of traffic $k$ at the $t$-th transmission attempt, where $S^{\tau}_{t, k} = 0$ if $c^{\tau}_{t, k} \neq 1$. $W^{\tau}_{k}$ represents the accumulated waiting time up to the start of TXOP $\tau$. Starting from the initial access delay $W_k^1 = \Delta W^1$, the waiting time for $\tau\ge2$ evolves recursively as:

\vspace{-14pt}
\begin{equation}
    W^{\tau}_{k}\! =\! \left( W^{\tau-1}_{k}\! +\! TXOP^{\tau-1}\! +\! \Delta W^{\tau} \right) \!\cdot\! \left(\! \!1\! -\!\! \sum_{\tau'=1}^{\tau-1} \sum_{t} c^{\tau'}_{t, k} \!\!\right),\!\!\!
\end{equation}
where $TXOP^{\tau}$ and $\Delta W^{\tau}$ denote the TXOP duration and the channel access delay at TXOP $\tau$, respectively.

The global objective is to minimize the 95P E2E latency of the VO LL traffic $j\in\mathcal{J}_{co}$. The global optimization problem is formulated as follows:\vspace{-14pt}

\begin{align*}
\min_{\boldsymbol{\mathbf{A}}} \quad 
\!&\!\!\!\! \mathcal{P}_{95} \big( \{ d_j \mid d_j \neq 0, j \in \mathcal{J}_{co} \} \big) \tag{P1} \label{P1} \\[-1pt]
\text{s.t.} \quad 
\!&\!\!\!\! x^{\tau}_{t, j}(a^{\tau}_t) \le 1 - \!\!\!\!\!\!\!\!\sum_{(\tau', t') < (\tau, t)} \!\!\!\!\!\!c^{\tau'}_{t', j}, \quad \forall \tau, t, j\in\mathcal{J}_{co} \tag{C1} \label{C1} \\[-1pt]
\!&\!\!\!\! W^{\tau}_{j} + S^{\tau}_{t, j} \le D^{\max}_{j}, \quad \forall \tau,t,j\in\mathcal{J}_{co} \tag{C2} \label{C2} \\[-1pt]
\!&\!\!\!\! \sum_{\tau} \sum_{t} x^{\tau}_{t,j}(a^{\tau}_t) \le Re^{\max}_{j}, \quad \forall  j\in\mathcal{J}_{co} \tag{C3} \label{C3} \\[-4pt]
\!&\!\!\!\! S^{\tau}_{t,j} \le TXOP^\tau, \quad \forall \tau,t,j\in\mathcal{J}_{co}, \tag{C4} \label{C4} \\[-1pt]
\!&\!\!\!\! \mathbb{E}_{k \in \mathcal{K}_{co} \!\setminus \mathcal{J}_{co}}\!\left[{\text{Throughput}(\mathbf{A})}\right] \!\ge\! \text{Throughput}^{\min}. \tag{C5} \label{C5}
\end{align*}\vspace{-14pt}

$\mathbf{A} \!=\! \{ a^{\tau}_{t} \!\mid \!\forall \tau,\! \forall t \}$ denotes the global decision set of $AP_{shr}$ across the entire time horizon 
and $\mathcal{P}_{95}(\cdot)$ represents the 95th-percentile function. 
The constraints respectively ensure: (\ref{C1}) no further scheduling after successful delivery, (\ref{C2}) adherence to the MPDU expiration time $D^{\max}_{j}$, (\ref{C3}) a maximum number of retransmissions $Re^{\max}_{j}$ for each traffic, (\ref{C4}) service times bounded by the duration $TXOP^{\tau}$, and (\ref{C5}) a minimum total time-averaged throughput to maintain basic service for non-VO traffic.

\vspace{-4pt}
\subsection{Surrogate Objective}
\vspace{-3pt}

The global optimization is non-causal and intractable, as it requires a priori knowledge of future traffic and stochastic channel delays $\Delta W^{\tau}$. Under strict causality constraints, we decompose this into a per-TXOP sequential decision process. Since 95P E2E latency increases severely when unprocessed traffic experience contention-dependent access delays $\Delta W^{\tau}$, our surrogate objective prioritizes traffics with the largest accumulated waiting time $W^{\tau}_{j}$. This truncates tail latency, yielding a tractable local optimization at each TXOP $\tau$:

\vspace{-9pt}
\begin{equation*}
\max_{\mathbf{a}^{\tau}} \quad \sum_{j \in \mathcal{J}_{co}} \sum_{t} c^{\tau}_{t, j} \cdot f(W^{\tau}_{j}), \tag{P2} \label{P2}
\end{equation*} \vspace{-12pt}

\noindent where $\mathbf{a}^{\tau} \!\!=\! \{ a^{\tau}_{t}\!\! \mid\! \forall t \}$ denotes the behavior sequence of $AP_{shr}$ at TXOP $\tau$, and
$f(\cdot)$ is a monotonically increasing function. Note that the surrogate problem is solved subject to the global constraints (\ref{C1})-(\ref{C5}). 
This sequential approach continuously curtails extreme waiting times to bound the latency distribution tail, facilitating the mitigation of 95P E2E latency within real-time causality constraints.
We design a DRL reward function $r_t$ to operationalize this objective and demonstrate its effectiveness in minimizing 95P E2E latency through extensive simulation results.

\vspace{-5pt}
\section{Deep Reinforcement Learning framework}
\label{sec:DRL-framework}
\vspace{-4pt}
\subsection{Deep Monte Carlo}
\label{subsec:deep_monte_carlo}
\vspace{-4pt}

Considering on-device learning, we adopt DDQN as our base algorithm for its low training cost and sample reuse for stable running.
To apply DDQN in on-device learning, two modifications are needed. First, to handle delayed rewards inherent in wireless networks, we introduce a delayed replay buffer that ensures fully collected transitions are used for training (Fig.~\ref{fig:ai-ml-framework}). Second, while standard DDQN relies on 1-step temporal difference (TD) estimation and a dual-network architecture to stably reduce TD estimation error, this approach imposes memory overhead on resource-constrained devices. To overcome this, we introduce deep Monte Carlo (Deep MC), which extends the TD-step $n$ to the end of the episode, effectively transitioning the algorithm to a MC estimation form. This modification naturally eliminates the need for a target network, reducing memory consumption. 

Although MC estimation is prone to high variance, we mitigate this by defining each TXOP ($\tau$) as an episode, where the limited number of transmissions per TXOP naturally bounds the variance of MC returns. This episodic structure is further justified by the stochastic intervals between TXOPs, which decouple temporal correlations and establish natural boundaries. We verify that Deep MC having single network achieves performance comparable to that of standard DDQN.

In both methods, the learning objective is identical: the main network $\theta$ is trained to approximate the expected return $Q_{\pi}(s,a;\theta)\!\!=\!\!\mathbb{E}_{s,a\sim\pi}[G_t|s,a;\theta]$. Here, $G_t \!\!\doteq\!\! \sum_{k=0}\!\gamma^k r_{t+k}$ is long-term reward, and $\gamma$ is discount rate, $0\!\leq\gamma\!\leq1$. The model $\theta$ trains using the gradient descent method $\theta\leftarrow\theta - \alpha\frac{\partial L(\theta)}{\partial\theta}$, $0<\alpha\leq1$. The loss function $L$ is defined as follows:

\vspace{-14pt}
\begin{align}
    L &= \mathbb{E}\Bigl[\bigl(\!\!\!\overbrace{Q\bigl(s_t,a_t;\theta\bigr)}^{\text{Prediction of model }\theta}\;\;\;-\!\!\!\!\!\!\!\!\!\!\overbrace{Y}^{\text{Target: expected return}}\!\!\!\!\!\!\!\!\!\!\! \bigr)^2\Bigr],
\end{align}
\vspace{-15pt}

\noindent where $Y$ denotes the target value that the model $\theta$ is intended to approximate (i.e., $Y$ corresponds to the expected return). $Y$ for DDQN and Deep MC are defined, respectively, as follows:
%

\vspace{-15pt}
\begin{align} 
    Y^{\text{DDQN}} \!&=\! \Bigl[\!~r_t+\gamma Q(s_{t+1},\underset{a}{\mathrm{argmax}} \ Q(s_{t+1},a;\theta);\theta^*)\!~\Bigr],\!\! 
    \label{eq:ddqn-target}\\
    Y^{\text{DeepMC}} \!&=\!\! \Bigl[\!~G_t:r_t+\gamma r_{t+1}+\gamma^2r_{t+2}+\cdots+\gamma^{T-t}r_{T}\!~\!\Bigr].\!\!
    \label{eq:DMC-target}
\end{align}
\vspace{-15pt}

For training, Deep MC no longer requires a target network ($\theta^*$) and eliminates the dependency on next-state samples ($s_{t+1}$), thereby reducing memory overhead. DDQN estimates long-term reward ($G_t$) via one-step bootstrapping, whereas Deep MC computes true long-term reward ($G_t$).
Consequently, Deep MC provides unbiased $Q_\pi(s,a)$ estimates but exhibits high variance due to accumulated reward randomness, whereas DDQN exhibits the opposite bias–variance trade-off.
We verify this by comparing their learning curves.

In addition, Deep MC reduces the computational workload during training. Let $\!S\!\!=\!\!\sum_{l=1}^{L-1}\!\!N^{(l)}\!N^{(l\!+\!1)}\!$, where $\!N^{(l)}\!$ is the size of the $l$-th layer of an $L$-layer multi-layer perceptron (MLP). The forward- and backward-propagation workloads are then $\!O^\mathcal{F}\!\!\approx\!\!2S\!$ and $\!O^\mathcal{B}\!\!\approx\!\!4S$, respectively~\cite{flops}. 
Since inference requires only a forward pass, its workload is identical for both algorithms: $O_{\text{inf}}=O^\mathcal{F}$.
For training, DDQN calculates $Q_{\pi}(s,\!a)$ three times per update, resulting in a training workload $\!O^{\text{DDQN}}_{\text{tr}}\!\approx\!B(O^\mathcal{B}\!\!+\!\!3O^\mathcal{F})$ with batch size $B$. In contrast, Deep MC requires only a single calculation of $Q_{\pi}(s,\!a)$ for training, giving the training workload $\!O^{\text{DeepMC}}_{\text{tr}}\!\approx\!B(O^\mathcal{B}\!\!+\!\!O^\mathcal{F})$. $O^{\text{DDQN}}_{\text{tr}}$ requires roughly 1.67$\times$ the computation of $O^{\text{DeepMC}}_{\text{tr}}$.

\begin{figure}[t]
    \centering
    \includegraphics[width=.88\linewidth]{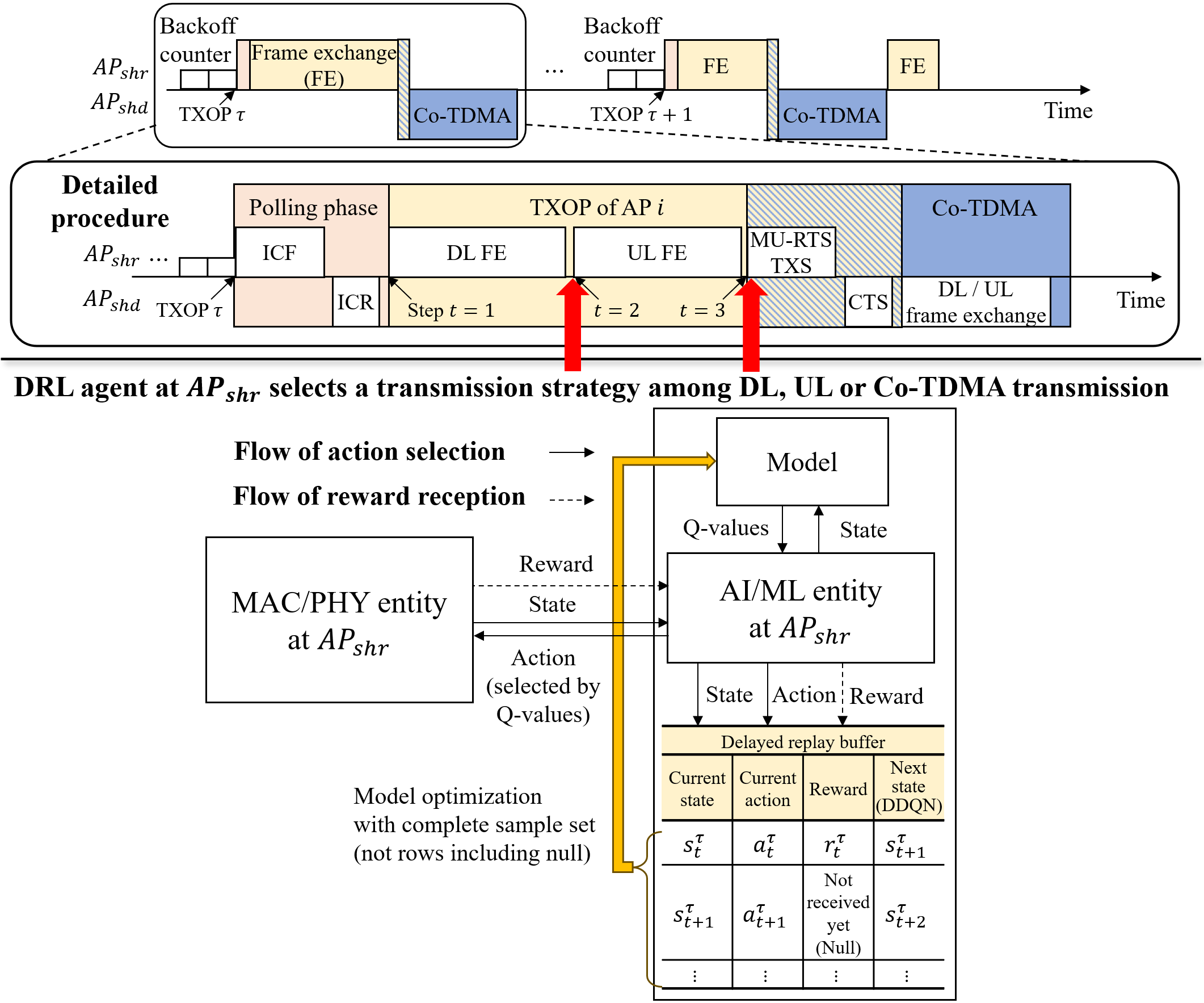}\vspace{-6pt}
    \caption{DRL framework}
    \label{fig:ai-ml-framework}
    \vspace{-20pt}
\end{figure}

\vspace{-6pt}
\subsection{Markov Decision Process Formulation}
\vspace{-4pt}
This section describes a Markov decision process (MDP) formulation for the problem~(\ref{P2}). Both DDQN and Deep MC address the same MDP problem.

\subsubsection {State} 
The state $s_t^{\tau}$ at time step $t$ within TXOP $\tau$ is defined as follows:

\vspace{-15pt}
\begin{equation}
    s_t^{\tau} = \left[AC^{\tau},\vec{\delta}_{t}^{\tau},\vec{Q}_{DL,t}^{\tau},\vec{Q}_{UL,t}^{\tau},\phi(\cdot;\tau,t),\vec{L}_{t}^{\tau},TXOP_{t}^{\tau}\right]\!,
\end{equation}\vspace{-14pt}

\noindent where $AC^{\tau}\!\in\!\{BE,\!BK,\!VI,\!VO\}$ indicates the access category (AC) at TXOP $\tau$. The optimal transmission strategy within a TXOP depends on the AC. 
For example, if an $AP_{shr}$ holds a VI TXOP and the DL VI traffic is not time-critical, serving VO traffic (via Co-TDMA, etc.) is more important.

$\vec{\delta}_{t}^{\tau}\!=\![\delta_{DL,t}^{\tau},\!\delta_{UL,t}^{\tau},\!\delta_{Co-TDMA,t}^{\tau}]$, where each $\delta_{a,t}^{\tau}\!\in\!\{-1,\!0\}$ and the negative value ($-1$) indicates that an action $a$ is infeasible (e.g., if the MAC entity of $AP_{shr}$ identifies that Co-TDMA is unnecessary by the ICF–ICR exchange).

To optimize the strategy for the remaining duration $TXOP_{t}^{\tau}$, the agent monitors its own DL traffic, UL traffic reported by STAs (via buffer status report frames), and traffic information from $AP_{shd}$ (via ICF-ICR exchange). These are denoted as $\vec{Q}_{DL,t}^{\tau}=[Q_{DL,t}^{AC,\tau}, \bar{Q}_{DL,t}^{VO,\tau}]$ and $\vec{Q}_{UL,t}^{\tau}=[Q_{UL,t}^{AC,\tau}, \bar{Q}_{UL,t}^{VO,\tau}]$, respectively.
$\bar{Q}$ means the amount of buffered traffic reported from the $AP_{shd}$.

$\phi(\cdot;\tau,t)$ denotes the generalized channel distribution parameter, intentionally abstracted to support diverse estimation methods. This study adopts a Gaussian Mixture Model (GMM) to characterize the channel distribution based on empirical measurements. 

$\vec{L}\! =\! [\min_{1,2}(\mathcal{D}^{AC}), \mu(\mathcal{D}^{AC}), \sigma^2(\mathcal{D}^{AC})]$ represents the statistical features of the queuing delay set $\mathcal{D}^{AC}$ for each AC, designed to explicitly capture buffer urgency.

\subsubsection {Action} 
At time $t$ within TXOP $\tau$, the selected action $a_t^{\tau}$ is defined as $a_t^{\tau}=\{\text{DL},\text{UL},\text{Co-TDMA}\}$, which represents the transmission strategy executed by the $AP_{shr}$. In on-device online learning, sustaining a high exploration rate is impractical. We employ a well-known decaying $\varepsilon$-greedy policy to balance exploratory and greedy actions.

\subsubsection {Reward}
For on-device online learning, the reward is designed to be based solely on information that $AP_{shr}$ can obtain locally. The reward $r_t^{\tau}$ for the action $a_t^{\tau}$ taken in state $s_t^{\tau}$ is defined as follows:

\vspace{-14pt}
\begin{equation}
r_t^{\tau} =
\begin{cases}
\!-1, & \!\!\!\!\text{for infeasible action},\\
\!r_{\text{failed}}, & \!\!\!\!\text{for failed transmission},\\
\displaystyle \!\sum_{k \in \mathcal{K}_{co} : c^{\tau}_{t,k}=1} \!\!\!\!\!\!\!\!w_k f(W^\tau_k),
& \!\!\!\!\text{for successful transmission}.
\end{cases}
\end{equation}
\vspace{-11pt}

$r_t^{\tau}\in\left[-1,1\right]$ is categorized into penalty and advantage rewards. The penalty consists of the maximum negative value -1 for an infeasible action and $r_{\text{failed}}$ for a failed transmission. We set $r_{\text{failed}}=-0.1$ based on heuristic tuning.


Unlike the monotonically increasing function $f(\cdot)$ in problem (\ref{P2}), we design a unimodal function $f(W^{\tau}_k)\! = \!\exp\!\left(\!-\lambda\!\cdot\!\left|\frac{W^{\tau}_{k}}{\hat{d}^{AC}}\!-\!1\right|\right)$, which increases the value of actions processing moderately delayed MPDUs near $\hat{d}^{AC}$ while decreasing the value for those significantly exceeding $\hat{d}^{AC}$.
To achieve this, normalized weight $w_k$ is designed as $w_k\! =\! f(W^\tau_k) /\! \sum_{l \in \mathcal{K}_{co} : c^{\tau}_{t,l}=1}\! f(W^\tau_l)$.
The value of actions according to the distance from $\hat{d}^{AC}$ is controlled by $\lambda$. A higher $\lambda$ reduces the value of actions processing MPDUs far from $\hat{d}^{AC}$, focusing optimization on improving the 95P E2E latency.

$\hat{d}^{AC}$ denotes the reference latency baseline for each AC, defined as the 95P E2E latency of successful MPDUs observed by $AP_{shr}$ over a historical window.
The 95P E2E latency depends on both $\Delta W^{\tau}$ and the scheduling strategy within TXOP $\tau$, being primarily governed by $\Delta W^{\tau}$.
With the latency baseline ($\hat{d}^{AC}$) primarily dictated by $\Delta W^{\tau}$, the reward design ensures rapid MPDU processing to prevent delays from exceeding the reference latency baseline $\hat{d}^{AC}$. 

This design inherently guarantees priority across MPDUs based on their ACs. For example, due to EDCA contention parameters, VI traffic is inherently limited to fewer transmission opportunities than VO, leading to $\hat{d}^{VI} > \hat{d}^{VO}$. Consequently, when VI and VO MPDUs experience the same latency, the VO MPDU yields a higher reward. While this ensures VO traffic is prioritized overall, this design also prevents severe throughput degradation by granting high rewards to urgent VI packets specifically when VO traffic is not in a critical state.

\begin{table}[t]
    \vspace{4pt}
    \centering
    \caption{Simulations \& learning parameters}
    \vspace{-4pt}
    \label{tab:simParams}
    \scalebox{0.9}{
        \begin{tabularx}{\columnwidth}{l|Y}
            \toprule
            Parameter&Parameter Value\\
            \midrule
            Modulation order & Data: MCS 7, Ctrl: MCS 0 \\
            Transmitter power & 21 dBm \\
            Guard interval & 800 ns\\
            Frequency & 5 GHz\\
            Bandwidth & 80 MHz\\
            Max. \# of aggregated MPDUs & 64 MPDUs\\
            Max. PPDU duration & 5.484 ms\\
            Max. \# of RUs & 4 (242-tone RUs) \\
            Max. \# of retransmission ($Re^{\max}_{j}$) &  7    \\
            MPDU expiration time ($D^{\max}_{j}$) &  300 ms \text{(VI)}, 50 ms \text{(VO)}~\cite{3gpp_ts_23_501_v20_1_0}    \\
            Total learning step & 5000\\
            Iterations & 30\\
            \midrule
            Failed transmission reward ($r_{\text{failed}}$) & -0.1 \\
            Discount rate ($\gamma$)& 0.9 \\
            Learning rate ($\alpha$) & 0.1 \\
            Replay buffer size ($N$) & 1000 samples \\
            Replay batch size ($B$) & 50 samples \\
            Target update frequency & 100 steps \\
            Optimizer & Adam \\
            MLP architecture (3 layers) &  (128, 128, 64) [type=float32] \\
            Activation function & Rectified linear unit (ReLU) \\
            \bottomrule
        \end{tabularx}
    }
    \vspace{-5pt}
\end{table}
\begin{table}[t]
\centering
\caption{Analytical workload and runtime based on Qualcomm IPQ5332 (Quad-core Arm Cortex-A53 @ 1.5\,GHz)\textsuperscript{*}}
\vspace{-5pt}
\label{tab:workload_runtime}
\footnotesize
\begin{tabular}{ccccc}
\toprule
\multicolumn{2}{c}{\multirow{2}{*}{\textbf{Workload}}} & $O^{\text{DDQN}}_{\text{tr}}$ & $O^{\text{DeepMC}}_{\text{tr}}$ & $O_{\text{inf}}$ \\
\multicolumn{2}{c}{} & 16.54 (\textbf{MFLOPs}) & 9.93 (\textbf{MFLOPs}) & 66.2 (\textbf{KFLOPs}) \\
\midrule
\multicolumn{2}{c}{\multirow{2}{*}{\textbf{Runtime}}}  & $R^{\text{DDQN}}_{\text{tr}}$ & $R^{\text{DeepMC}}_{\text{tr}}$ & $R_{\text{inf}}$ \\
\multicolumn{2}{c}{} & 0.345 \textbf{(ms)} & 0.207 \textbf{(ms)} & 1.38 \textbf{(\textmu s)}\\
\bottomrule
\end{tabular}
\\[2pt]
\begin{minipage}{\linewidth}
\raggedright
\scriptsize{\textsuperscript{*}Runtime is estimated as $R=O/FLOPS$~\cite{roofline}, with Peak FLOPS $\!=\!(\text{Cores})\!\times\!(\text{Clock})\!\times\!(\text{FLOPs/cycle/core})=4\!\times\!1.5\text{GHz}\!\times\!8\!=\!48$~GFLOPS, assuming 8 FLOPs/cycle/core (Cortex-A53 NEON FP32 FMA~\cite{cpu_spec}).}
\end{minipage}
\vspace{-18pt}
\end{table}

Rewards for successful transmissions are collected during the TXOP of each STA or $AP_{shd}$, inserted into a delayed replay buffer, and used for training, as illustrated in Fig.~\ref{fig:ai-ml-framework}.

\begin{figure*}[t]
\centering
\begin{minipage}[t]{0.25\textwidth}
    \centering
    \vspace{0pt}
    \captionsetup[subfigure]{aboveskip=2pt}
    \begin{subfigure}{\textwidth}
        \centering
        \includegraphics[width=\linewidth]{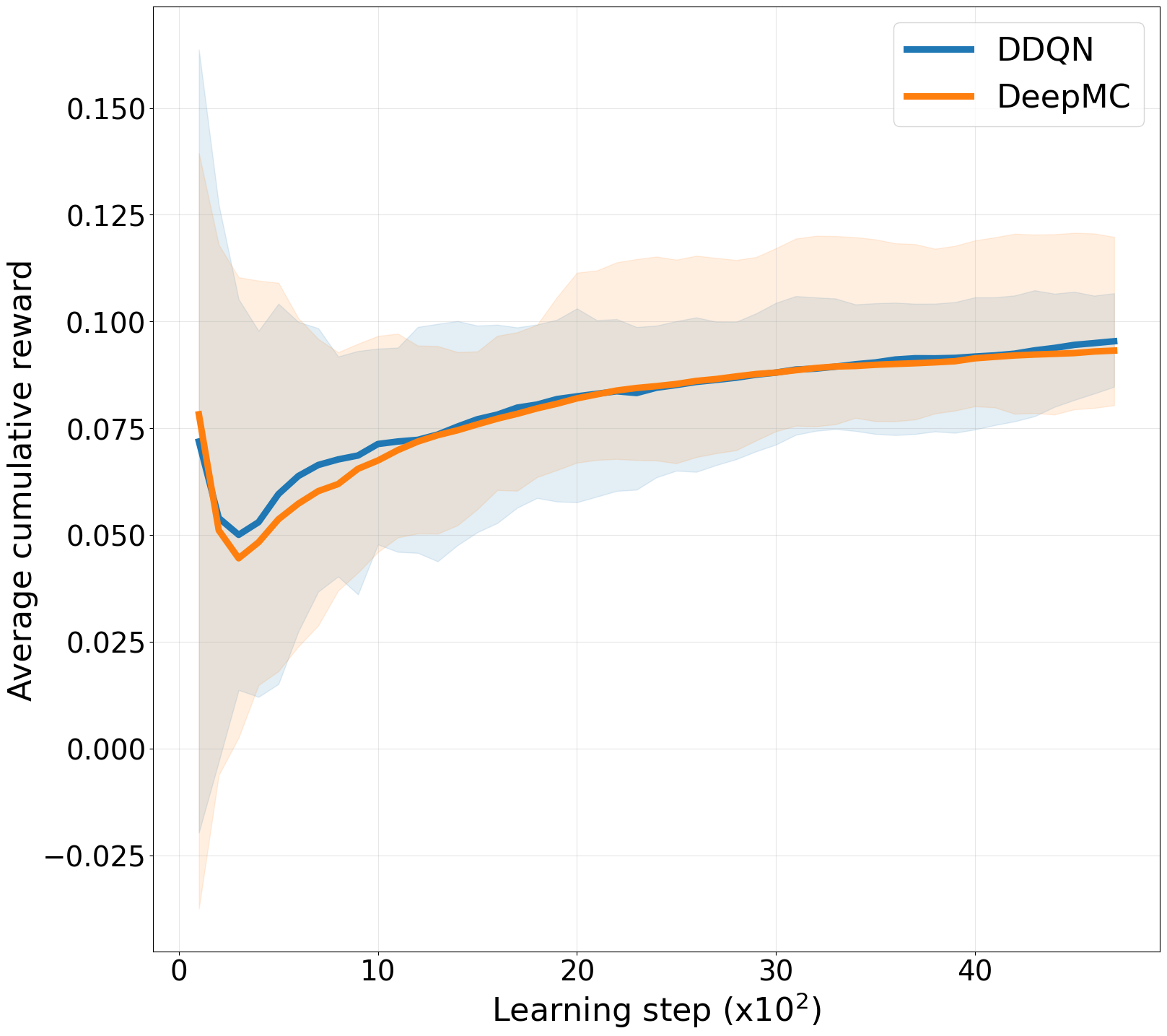}
        \caption{Average cumulative reward}
        \label{fig:learning_reward}
    \end{subfigure} \\ [3pt]
    \begin{subfigure}{\textwidth}
        \centering
        \includegraphics[width=\linewidth]{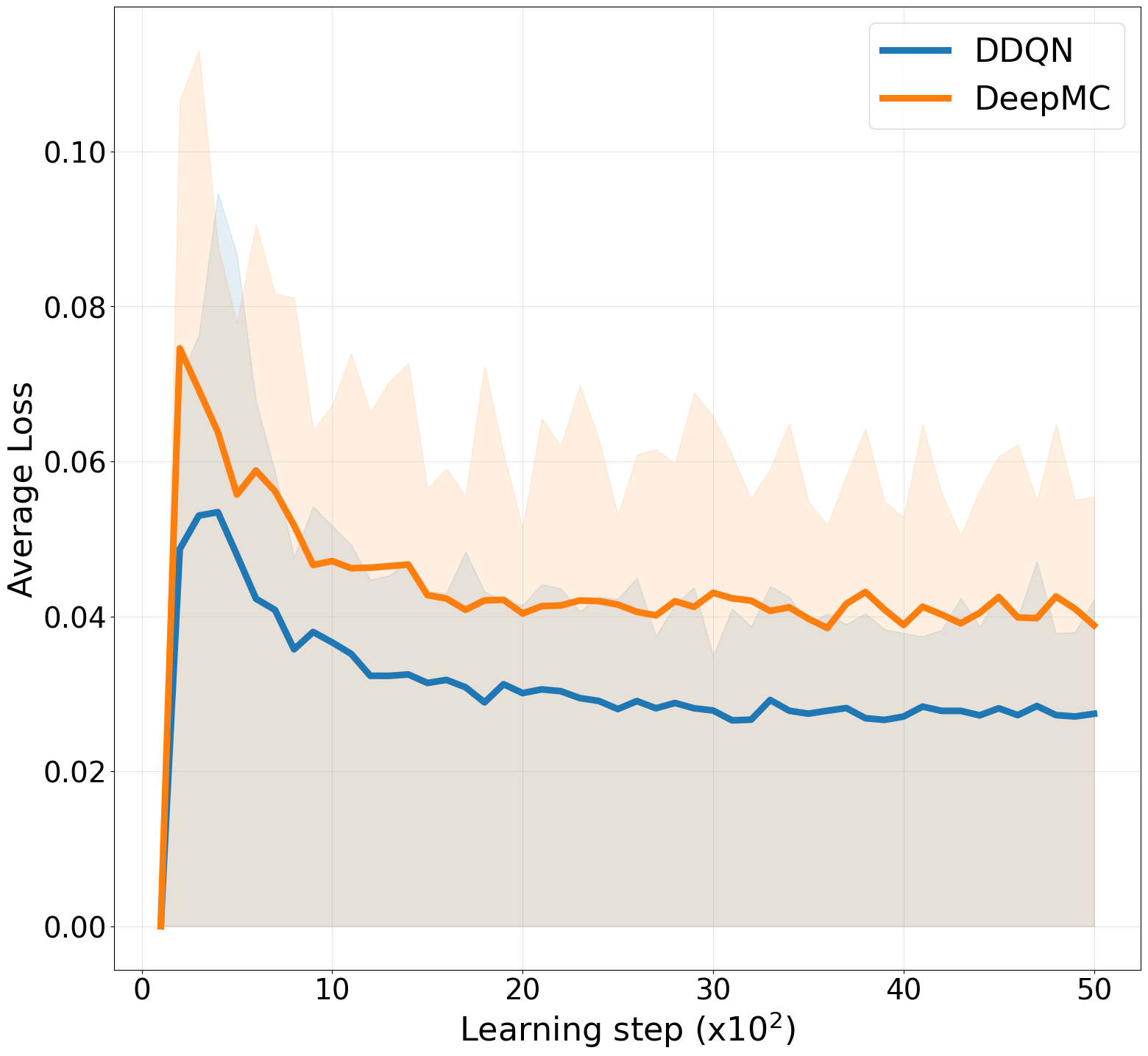}
        \caption{Average Loss}
        \label{fig:learning_loss}
    \end{subfigure}
    \vspace{-18pt}
    \caption{Learning curves during training for 6 VI STAs scenario}
    \label{fig:learning_graph}
\end{minipage}
\hfill
\vrule
\hfill
\begin{minipage}[t]{0.725\textwidth}
    \centering
    \vspace{1pt}
    \captionsetup[subfigure]{aboveskip=2pt}
    \begin{subfigure}{\textwidth}
        \centering
        \includegraphics[width=\linewidth]{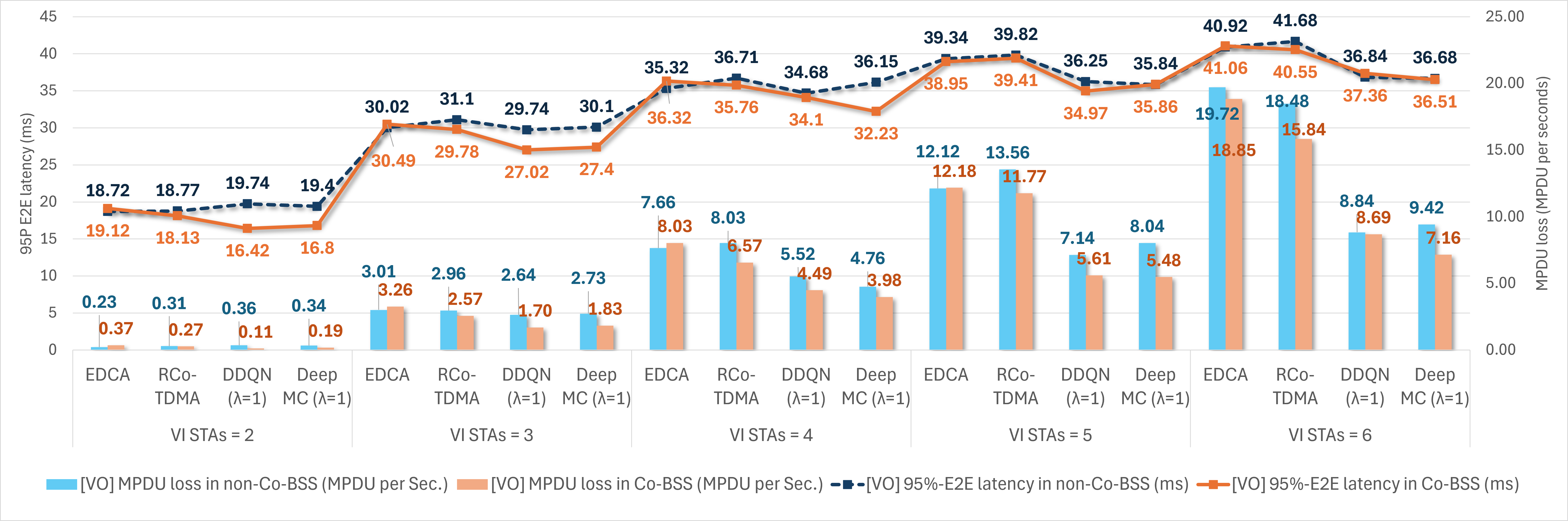}
        \caption{MPDU loss and 95P E2E latency}
        \label{fig:rtmg_mpdu_loss}
    \end{subfigure} \\ [8pt]
    \begin{subfigure}{\textwidth}
        \centering
        \includegraphics[width=\linewidth]{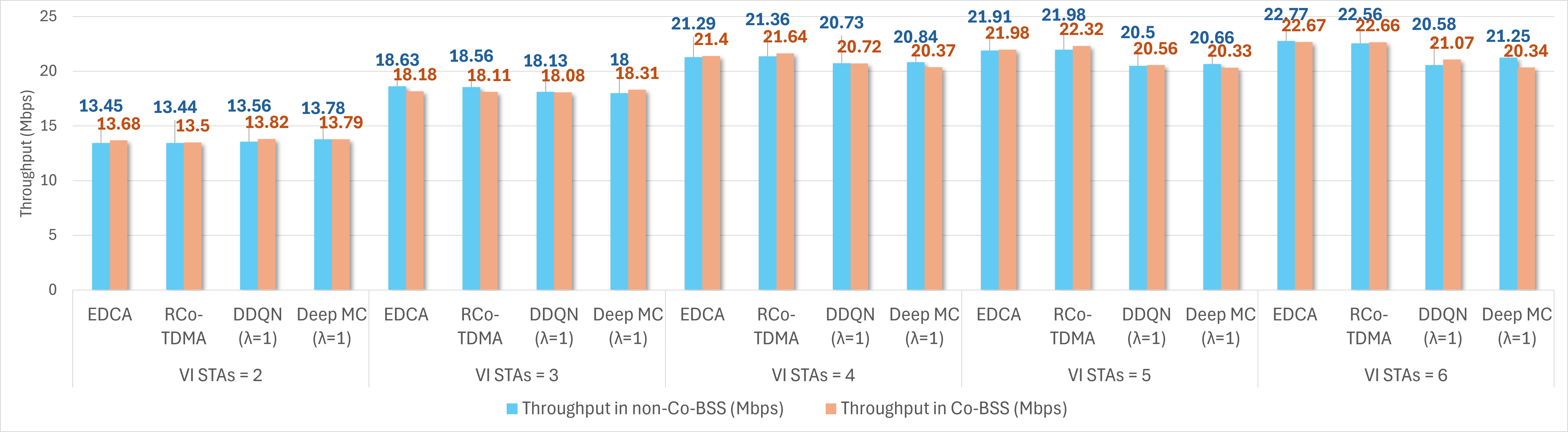}
        \caption{Aggregate throughput}
        \label{fig:rtmg_throughput}
    \end{subfigure}
    \vspace{-18pt}
    \addtocounter{figure}{-1} %
    \captionof{figure}{Performance comparison of various MAC scheduling schemes according to the number of VI STAs}
    \label{fig:comp_schemes}
\end{minipage}
\vspace{-22pt}
\end{figure*}

\vspace{-5pt}
\section{Results}
\vspace{-4pt}

We conducted system-level simulations using  \textit{network simulator 3} (ns-3) for practical evaluation. Simulations were conducted over 30 iterations, each consisting of 5,000 training steps, to evaluate average online learning performance. Except for learning curves, all results are averaged over these iterations and measured during a 9-second evaluation phase following the completion of 5,000 steps. 
To evaluate the 95P E2E latency of VO traffic under varying channel contention ($\Delta W^{\tau}$), we scale the number of VI STAs per BSS from 2 to 6. To model practical delay constraint and prevent unbounded queuing, the 
MPDU expiration times for VI and VO are set to 300 ms and 50 ms, respectively, with reference to representative service latency characteristics in \cite{3gpp_ts_23_501_v20_1_0}. MPDUs not served within these limits are discarded. Other key parameters are summarized in Table~\ref{tab:simParams}.

\vspace{-5pt}
\subsection{On-device resource analysis}
\vspace{-4pt}


With buffer size $N{=}1000$ and the MLP model ($\approx$134KB), Deep MC requires a total memory footprint of 399KB (265KB buffer, 134KB model) --- nearly 50\% less than the 793KB (525KB buffer, 268KB model) required by DDQN. This gap stems from (1) DDQN's additional target network, and (2) the per-sample size: each Deep MC sample stores the state (65 floats), reward (1 float), and action (1 int), totaling 265 bytes, whereas DDQN must also store the next-state (65 floats), nearly doubling the sample size to 525 bytes.

In addition, Deep MC incurs a lower computational workload (Sec.~\ref{subsec:deep_monte_carlo}), resulting in a shorter on-device execution time. We estimated this runtime analytically via the roofline model of~\cite{roofline}, based on the Cortex-A53 specifications of the Qualcomm IPQ5332, rather than through on-device measurement. As shown in Table~\ref{tab:workload_runtime}, the inference runtime $R_{\text{inf}}$ remains below the SIFS duration (16\,$\mu$s). Although training runtime $R_{\text{tr}}$ is orders of magnitude longer than $R_{\text{inf}}$, unlike the inference workload $\!O_{\text{inf}}$, the training workload $O_{\text{tr}}$ is not strictly bound by real-time constraints and can be flexibly scheduled across multiple time slots or via asynchronous hardware execution.

These analyses verify that Deep MC can contribute to alleviating the hardware burden of on-device training and rapidly adapting to network dynamics.


\vspace{-5pt}
\subsection{Learning analysis for DRL}
\vspace{-4pt}
Fig.~\ref{fig:learning_graph} presents the online learning performance of Deep MC and DDQN, averaged across 30 iterations. Fig.~\ref{fig:learning_reward} illustrates the average cumulative reward, which evaluates the agent's decision-making quality and policy convergence. The results show that despite using only a single network, Deep MC achieves stable convergence comparable to standard DDQN without sharp performance degradation. Notably, Deep MC attains a higher maximum reward. This advantage directly stems from the zero-bias nature of its \textit{Monte Carlo} estimation.

Fig.~\ref{fig:learning_loss} depicts the average loss representing the estimation error. Here, Deep MC exhibits a higher loss than DDQN. 
This stems from the higher variance inherent in \textit{Monte Carlo} estimation. 
Nevertheless, the steady convergence of both curves confirms that bounding episodes by TXOP effectively controls this variance, ensuring reliable on-device training.

\vspace{-5pt}
\subsection{Comparison of scheduling methods}
\vspace{-4pt}

We compared the performance of non-Co-TDMA (EDCA), rule-based Co-TDMA (RCo-TDMA)~\cite{Lee2025}, and DRL-based Co-TDMA scheduling methods under various network conditions as the number of VI STAs per BSS increased from 2 to 6.
As shown in Fig.~\ref{fig:comp_schemes}, the performance was evaluated based on three key metrics emphasized in IEEE 802.11bn: throughput, latency, and MPDU loss.

As illustrated in Fig.~\ref{fig:rtmg_mpdu_loss}, an increase in the number of VI STAs leads to higher network congestion, resulting in an overall increase in latency and a higher incidence of MPDU loss. While the RCo-TDMA reduces latency and MPDU loss compared to the EDCA, the improvement is relatively marginal. Furthermore, performance improvements in $\mathcal{B}_{co}$ lead to increased latency and MPDU loss in $\mathcal{B}_{un}$.

In contrast, when DRL-based methods such as DDQN or Deep MC are applied, further improved performance metrics are observed in both $\mathcal{B}_{co}$ and $\mathcal{B}_{un}$. Specifically, when the number of VI STAs is two, the network is less congested, letting the DRL agent concentrate on optimizing the $\mathcal{B}_{co}$. On the other hand, as the number of VI STAs increases and the network becomes more congested, the algorithms adapt to consider collisions in the adjacent $\mathcal{B}_{un}$. This suggests that while conventional algorithms (EDCA or RCo-TDMA) struggle to adapt to varying network conditions, DRL-based algorithms can perceive the network state based on input features and perform adaptive scheduling.

Fig.~\ref{fig:rtmg_throughput} displays the variations in total network throughput. It is observed that the throughput of the DRL-based methods is lower than that of the conventional algorithms as network congestion intensifies. This phenomenon is interpreted as a trade-off with latency; since the reward function was designed to prioritize latency reduction, the throughput performance was affected accordingly.

Among the two DRL algorithms, Deep MC generally demonstrates superior performance. Notably, Deep MC achieves robust performance despite having a simpler architecture with fewer neural networks compared to DDQN.

\vspace{-5pt}
\subsection{Comparison of reward parameters}
\begin{figure}[t]
    \centering
    \begin{subfigure}{0.37\textwidth}
        \centering
        \includegraphics[width=\linewidth]{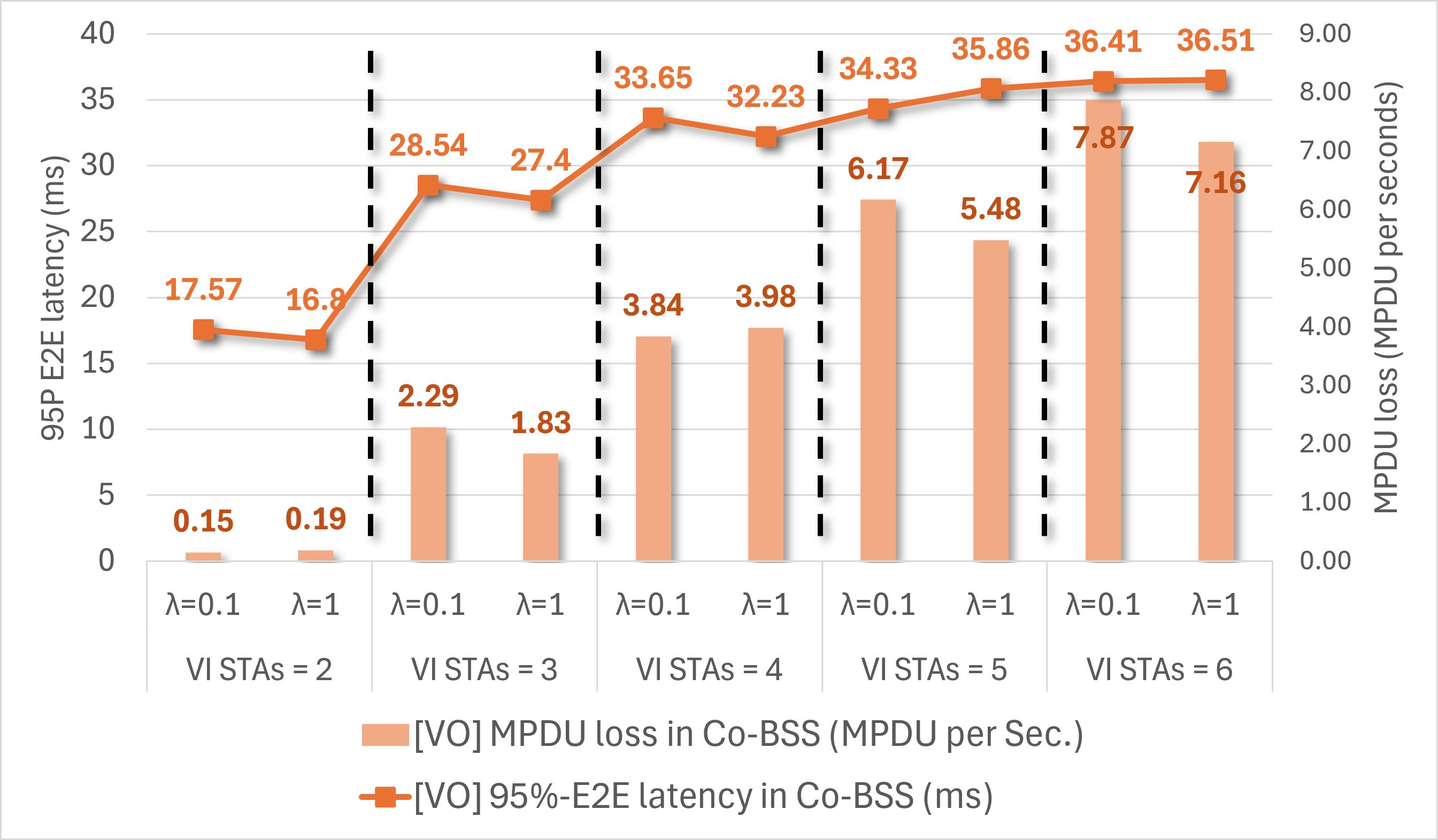}\vspace{-3pt}
        \caption{MPDU loss and 95P E2E latency}
        \label{fig:rscope_result}
    \end{subfigure} \\ [1pt]
    \begin{subfigure}{0.37\textwidth}
        \centering
        \includegraphics[width=\linewidth]{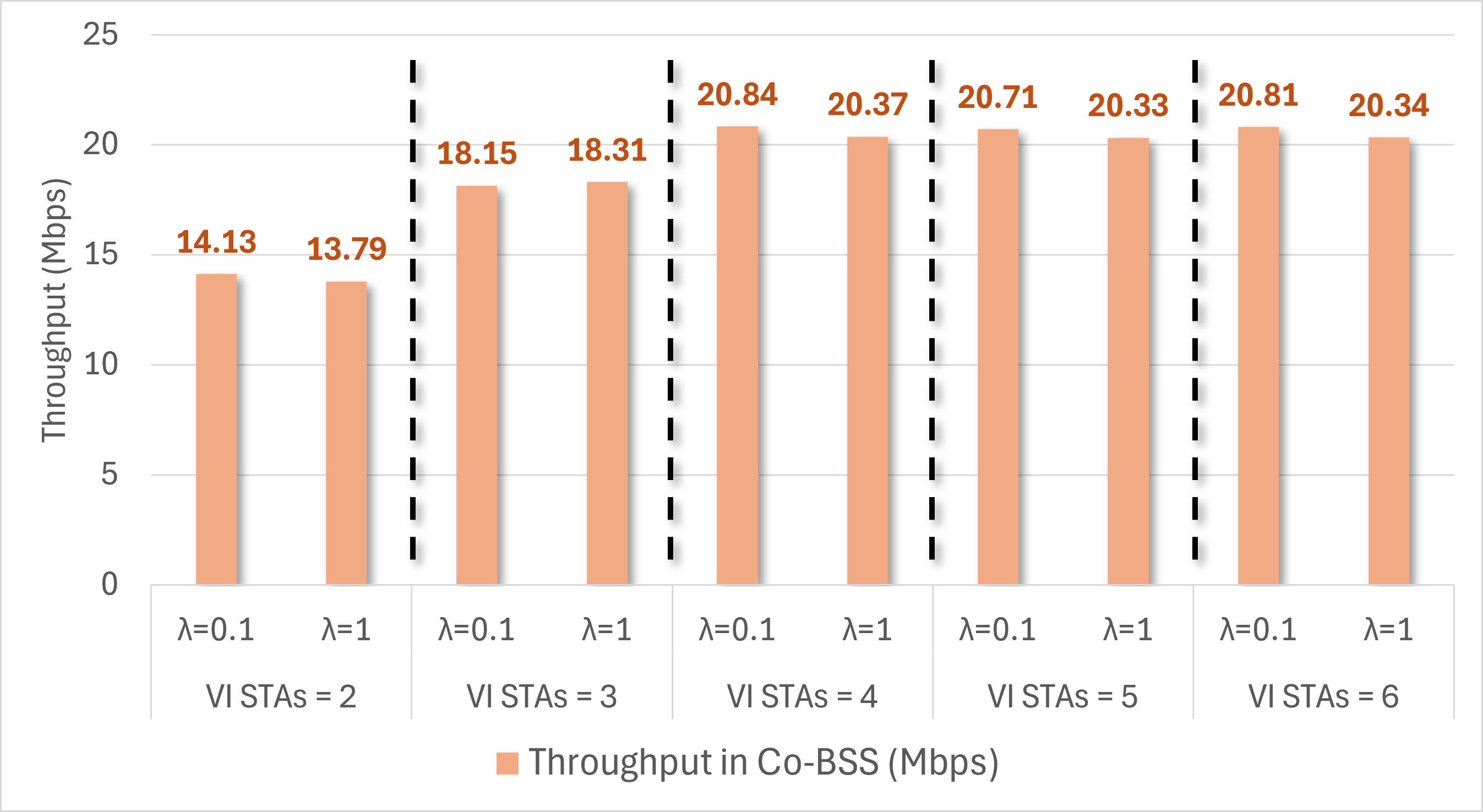}\vspace{-4pt}
        \caption{Aggregate throughput}
        \label{fig:rscope_throughput}
        \vspace{-6pt}
    \end{subfigure}
    \caption{Performance comparison of Deep MC according to $\lambda$}
    \label{fig:rscope}
    \vspace{-22pt}
\end{figure}

\vspace{-4pt}
We investigated the impact of reward design—a pivotal element in reinforcement learning—on scheduling performance. 
Specifically, the reward function was configured to be more sensitive to deviations from the reference latency $\hat{d}^{AC}$ when $\lambda = 1$ compared to when $\lambda = 0.1$.
Fig.~\ref{fig:rscope} illustrates the performance variations of Deep MC-based scheduling as the number of VI STAs increases. As shown in Fig.~\ref{fig:rscope}, it is observed that the network throughput of the $\mathcal{B}_{co}$ is slightly lower when $\lambda = 1$ than when $\lambda = 0.1$. However, this is compensated by superior performance in terms of MPDU loss and latency. Under relatively low network congestion, the improvement in latency is more pronounced. Conversely, as the network becomes increasingly congested, the reduction in MPDU loss becomes more significant. These results indicate that a higher $\lambda$ value effectively prioritizes reliability and timeliness over throughput by more aggressively penalizing delays and MPDU drops.

\color{black}

\vspace{-5pt}
\section{Conclusion}
\vspace{-4pt}


In this paper, we proposed a DRL-based on-device online learning framework for Co-TDMA scheduling, a key mechanism of IEEE 802.11bn (Wi-Fi 8), combining a memory- and compute-efficient Deep MC algorithm with a reward design that regulates the trade-off between 95P E2E latency and aggregate throughput. System-level simulations (ns-3) show that this approach further reduces the worst-case latency of VO traffic beyond what Co-TDMA alone achieves, particularly in networks congested with VI traffic, while remaining suitable for resource-constrained on-device deployment. Although validated with a single RTA, the framework is readily extendable to multiple RTAs, since the MDP design already accounts for this. Future work will consider multi-agent RL for cooperative scheduling among multiple sharing APs in advanced MAPC scenarios.

\vspace{-10pt}

\bibliographystyle{IEEEtran}
\bibliography{CCNC-2027-ref}

\end{document}